\documentclass[10pt]{article}

\usepackage[english]{babel}
\usepackage[utf8]{inputenc}
\usepackage{amsmath}
\usepackage{amsthm} 
\usepackage{empheq}
\usepackage{amssymb}
\usepackage{graphicx} 
\usepackage[font=small, width=1.1\textwidth]{caption}
\usepackage{float}

\usepackage{cancel} 
\usepackage{relsize} 

\usepackage{mdframed} 
\usepackage{framed} 
\usepackage[most]{tcolorbox} 
\tcbuselibrary{breakable}

\usepackage{booktabs} 
\usepackage{multicol} 

\usepackage{abstract} 
\usepackage{natbib}

\usepackage{lineno} 
\newcommand*\patchAmsMathEnvironmentForLineno[1]{%
  \expandafter\let\csname old#1\expandafter\endcsname\csname #1\endcsname
  \expandafter\let\csname oldend#1\expandafter\endcsname\csname end#1\endcsname
  \renewenvironment{#1}%
     {\linenomath\csname old#1\endcsname}%
     {\csname oldend#1\endcsname\endlinenomath}}%
\newcommand*\patchBothAmsMathEnvironmentsForLineno[1]{%
  \patchAmsMathEnvironmentForLineno{#1}%
  \patchAmsMathEnvironmentForLineno{#1*}}%
\AtBeginDocument{%
\patchBothAmsMathEnvironmentsForLineno{equation}%
\patchBothAmsMathEnvironmentsForLineno{align}%
\patchBothAmsMathEnvironmentsForLineno{flalign}%
\patchBothAmsMathEnvironmentsForLineno{alignat}%
\patchBothAmsMathEnvironmentsForLineno{gather}%
\patchBothAmsMathEnvironmentsForLineno{multline}%
}

\title{\textbf{\LARGE{Goodbye to all that}} \\ \textbf{\large{Measurability, non-identifiability, and the end of the Price equation}}}
\author{ \normalsize{Pradeep Pillai$^{\dagger}$}\\
\normalsize{$^{\dagger}$Corresponding author email: pradeep.research@gmail.com} }

\date{}

\begin{document}

  \maketitle
\begin{abstract} \noindent 
The classic Price equation is a mathematical expression that has been used as a fundamental tool in evolutionary biology for over half a century  -- a tool that was purportedly critical for studying topics like multilevel selection and altruism, and more recently through its extensions, the effects of biodiversity on ecosystem `functioning' in ecology. What unites all these extensions and formulations at an abstract level is the fact that the Price equation can be seen as representing a fundamental partitioning of total system change into two disjoint categories whose effects are then explicitly quantified: \emph{variational} change and \emph{transformational} change. We mathematically demonstrate here, however, that the Price equation cannot carry out the  measurement functions attributed to it because the partitioned terms upon which the equation is based are non-identifiable and thus non-quantifiable. Without knowing the specific historical trajectory or full path of system change the equation can have no descriptive or inferential value. Nor can one hope to treat the quantification of  terms obtained from any specific path as a canonical or standardized form of measurement. There appears no conceivable solution to this non-identifiability problem, bringing into question the over half a century use of this supposed identity.
\end{abstract}



\begin{multicols}{2}

\subsection*{Introduction}

When considered abstractly, the Price equation \citep{price_70,price_72}  reduces down to a simple statement dividing some total change in a system into two distinct compartments. Specifically, for a system made up of a set of individual entities, each associated with a per unit or per capita property value (like trait value or an ecosystem function like carbon fixation), the Price equation presents the total change in the aggregate property value of the system as having arisen from both the effects due to individuals growing or reproducing at different rates (\emph{variational} change, $V$), and from the effects of changes in the per capita property of each individual  \citep[\emph{transformational} change, $T$;][]{lewontin_85, pillai.gouhier_18, pillai.gouhier_19}.  If we take $\phi'$ to represent the final observed state of the system (total property value of a set of entities), and $\phi_{_V}$ to represent the system state expected after changes arising from variation in individual growth rates has occurred (\emph{variational} change), then the difference between these two states gives the state change that is attributable to \emph{transformational} shifts in the system, $\Delta \phi_{_T} = \phi'-  \phi_{_V}$. Rewriting this gives us a simple expression for the Price equation in terms of the total or aggregate property states: 
\begin{align} \label{eq:price_aggregate}
  \phi' \;=\; \phi_{_V} \;+\; \Delta \phi_{_T} 
\end{align}
Note that the aggregate expression for the Price equation above assumes that the partial changes or intermediate states in the system can be represented either directly as \emph{states} (e.g., $\phi_V$) or as simple \emph{displacements} in a state space (e.g., $\Delta \phi_T$). The problematic nature of this assumption will become clear further below. 

Equation \eqref{eq:price_aggregate} can be easily disaggregated or resolved so as to express changes in terms of the fitnesses and per capita property values of the individual entities (see below). But in order to actually understand the inability of Price equation to infer or properly quantify the variational and transformational changes that occur it may be preferable to rewrite the above expression so as to provide explicit expressions to measure changes in $V$ and $T$. 

If $\phi'$ is the final state (total observed property value) of a system, and $\phi_0$ is the initial state, then the net change in the system property will be $\Delta \phi =\phi'-\phi_0$. We also assume the system state is itself the aggregate property of a set of entities (e.g., species or groups), $\phi=\sum_i \phi_i$. The property of the $i^{th}$ entity (species/group), $\phi_i$, is itself the product of the number of individuals in the group, $x_i$, and the per capita property value of all individuals in group $i$,  $\varphi_i$, such that $\phi_i =x_i\cdot\varphi_i$. If the initial and final states are given by $(x_{0_i}, \varphi_{0_i}$) and $(x'_{_i}, \varphi'_{_i})$, then the total system change for the $i^{th}$ species/group can be written as $\Delta \phi_i = x'_{i} \varphi'_{i}  - x_{0_i} \varphi_{0_i}$.  As is often done, we can open up the expression $\Delta \phi_i$ using simple algebra to get
\begin{align} \label{eq:discrete_chainrule}
  \Delta \phi_i \,=\, \Delta \left(x_i \,\cdot \varphi_i \right)  \,&=\,  \mathrm{\varphi}_{0_i}  \left( \Delta x_i \right) \; +\; x'_{i}  \left( \Delta \varphi_i \right) .
\end{align}
We assume for convenience that all individuals in a group $i$ have identical per capita properties, $\varphi_i$, and experience the same changes in property value and growth rate, or alternatively, that all individuals are grouped according to their property values and growth rate. Total change in the system property, $\Delta \phi$, is then simply the sum of all individual changes
\begin{align} \label{eq:price_foundation}
  \Delta \phi = \sum_i \Delta \phi_i &= \sum_i \mathrm{\varphi}_{0_i}  \left( \Delta x_i \right) + \sum_i x'_{i}  \left( \Delta \varphi_i \right) \\
  \;&=\; \qquad V \qquad \;\;+ \; \qquad T
\end{align}

\begin{figure}[H]
  \centering
  \includegraphics[width=0.52\textheight]{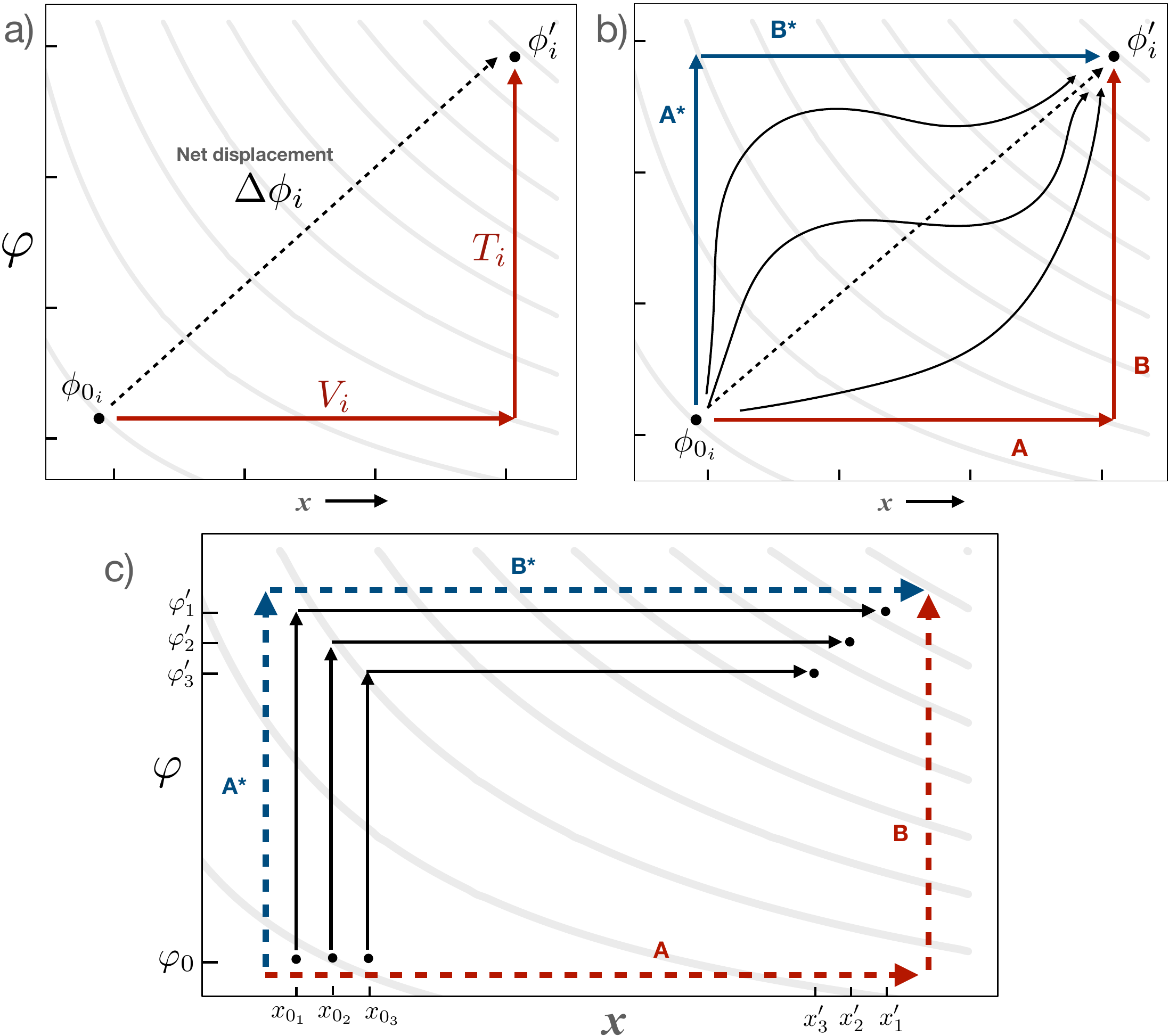}
  \caption{\textbf{Contour map for Price equation changes} Contour map showing gradient of change in system property $\phi=x\cdot \varphi$. Each contour or isoline represents a single value of $\phi$. (a) The specific variational, \emph{V}, and transformational, \emph{T}, changes implicitly assumed in the classic Price equation. (b) Examples of multiple paths that are possible between endpoints in a field, including the rectangle edges obtained by simple algebraic manipulation in Eq. \eqref{eq:classic_partition} and \eqref{eq:alt_partition} i.e., Path $A^*B^*$, and the classic Price partitioning Path $AB$. (c) Case study with three species, where Path $A^*B^*$ is assumed to be the true trajectory of change. All three species start with the same initial property value, $\varphi_0$.}
  \label{Fig:contourmap}
\end{figure}

The above expression (Eq \eqref{eq:price_foundation}) represents the \emph{fundamental partition} that is the foundation of the classic Price equation. It involves  dividing the total observed system change into two disjoint parts (Fig. \ref{Fig:contourmap}a): variational change, $V$, and transformational change, $T$ \citep[][]{lewontin_85, pillai.gouhier_18, pillai.gouhier_19}.  \emph{Variational} change in the system represents the part of the total change that is due to the different  growth rates of individual entities (e.g., species or groups) in the population, $V= \sum_i \mathrm{\varphi}_{0_i}  ( \Delta x_i )$. The second term gives the \emph{transformational} change, which represents effects arising from any additional changes that are not due to individual growth rates, including direct changes in the properties themselves over time, such as those arising from developmental growth, or the effects of drift, ecological interactions,  or processes like multilevel selection, $T =\sum_i  x'_{i} ( \Delta \varphi_i )$. In the classic or standard formulation of the Price equation, only the part of the variational change, $V$ (as represented by the Price selection effect), is considered (see below).

To obtain the classic formulation of the Price equation based on \emph{selectional partitioning} we can reframe this change in abundances or densities in terms of variation in \emph{fitness}, $w$, where the fitness of the $i^{th}$ group (or species, subpopulation, etc) is $w_i=  x'_i / x_{0_i}$, and where the average fitness, $\overline{w}$, is the average defined over the total initial number of individuals summed across all groups, $\sum_i x_{0_i}$,  in the system: $\overline{w}= \sum_i (x_{0_i}\cdot w_i )/ \sum_i x_{0_i} = \sum_i x'_i / \sum_i x_{0_i}$. After summing across all groups we get
\begin{align}
      \sum_i x_{0_i} \left( w_i\, \varphi'_{i} -   \varphi_{0_i} \right)   \;\;&=\;\; \sum_i x_{0_i}\cdot \varphi_{0_i} \left( w_i - 1  \right) \notag \quad\quad\quad\quad\quad\\ &\quad\quad\quad + \; \sum_i x_{0_i}\cdot w_i \left( \Delta \varphi_i \right).   \notag  
\end{align}
We can then, after slightly rearranging the variational term, find the averages across all  individuals by dividing all the summed terms by the total initial number of individuals in the population, $\sum_i x_{0_i}$ (note that this will give the average across all \emph{individuals} in the population):  
\begin{align}\label{eq:price_classic}
         \overline{ w \, \varphi'}      \; &=  \;  \mathbb{E} \left[ W ,\, \Phi_0 \right]  \; +\; \mathbb{E} \left[  \mathrm{W} \cdot \Delta \Phi \right]  \notag\\
       \overline{w} \left( \overline{ w_{_\mathrm{rel}}  \, \varphi'}  -   \overline{\varphi_0} \right)   &=    \mathrm{Cov}\left[ W ,\, \Phi_0 \right]    + \mathbb{E} \left[  W \cdot \Delta \Phi \right]  , 
\end{align}
where both $W$ and $\Phi$ represent the random variables for fitness and per capita property value, respectively, and where we define relative fitness of an individual as $w_{\mathrm{rel}} = w_i/\overline{w}$. The expression above represents the classic \emph{selectional} Price equation partitioning (as opposed to the more fundamental \emph{variational} partitioning seen in Eq. \eqref{eq:price_foundation}). The covariance term on the RHS of Eq. \eqref{eq:price_classic} represents the selectional Price equation's \emph{selection} term, $S= \mathrm{Cov}[ W ,\, \Phi_0]$ while the second term on the RHS represents the average transformational effect, $\overline{T} = \overline{w\cdot \Delta\varphi}$. The total quantity measured by the LHS of the classic selectional Price expression, $\overline{w}\,\Delta\overline{\varphi}$, represents the effect of the shift in the average property/trait value. When stating or deriving the Price equation in evolutionary ecology the total change is usually represented by the selectional partition shown in Eq. \eqref{eq:price_classic}. 

\end{multicols}
\begin{multicols}{2}

It has been taken for granted that this standard (and unexamined) way of foundationally breaking down total change into what we have called variational and transformational changes is unproblematic. However, a quick check with simple algebra will make it clear that this is not the case. Returning to the initial partition, Eq. \eqref{eq:price_foundation}, we can see that for any given species/group $i$ we can write out the total change as $\Delta (x_i\varphi_i) = \Delta x_i \cdot \varphi_i +  x_i\cdot \Delta\varphi_i  + \Delta x_i \cdot\Delta \varphi_i$. By using this simple discrete analog to the product rule \citep[see Pillai and Gouhier's Fig. 3 in][]{bourrat.godsoe.ea_23} we can simplify the expression for total change into multiple forms, most notably
\begin{align} 
  \Delta \phi_i = \Delta \left(x_i \,\cdot \varphi_i \right)  \,&=\, \mathrm{\varphi}_{0_i}\left( \Delta x_i \right) \; +\; x'_{i}  \left( \Delta \varphi_i \right) \label{eq:classic_partition} \\
   \,&=\,   \varphi'_{i} \, \left( \Delta x_i \right) \; +\;  x_{0_i}\left( \Delta \varphi_i \right). \label{eq:alt_partition}
\end{align}
Both partitioning schemes (Eqs. \eqref{eq:classic_partition} and \eqref{eq:alt_partition}) represent symmetric and opposite ways of dividing, allocating and quantifying variational and transformational change. If we take the contour map associated with the scalar field $\phi_i(x_i, \varphi_i)$ (where each contour line indicates points in space $(x_i, \varphi_i)$ such that the property value $\phi_i$ is constant), then the changes  in \eqref{eq:classic_partition} and \eqref{eq:alt_partition}  can be seen to represent two different paths at opposite edges of a rectangle that measure different partitioned changes in $\phi_i$ (with the initial and final states at opposite vertices, Fig. \ref{Fig:contourmap}b). In both cases variational change is represented by the changes occurring along the horizontal path and transformational change is that which occurs along the vertical displacement, $\Delta \varphi_i$ (Fig. \ref{Fig:contourmap}b). The classic Price partition, Eq. \eqref{eq:classic_partition}, follows the path traced out by the lower right side of the rectangle (defined by the sequential order `$V$ then $T$', or $V\rightarrow T$), and the equally valid alternative partition following the top left edge of the rectangle ($T\rightarrow V$, Eq. \eqref{eq:alt_partition}, Fig. \ref{Fig:contourmap}b). Both represent distinct and \emph{equally valid} paths of change for entity $i$; neither can be considered as a more meaningful or `true' path. 

Although the lower right trajectory (Path $AB$ in Fig.\ref{Fig:contourmap}b) is the path that has been implicitly assumed to be the one followed in the classic Price equation, it does \emph{not} actually represent any real or measured  system change, and more importantly, the assumed path has no special epistemic value -- that is, aside from it being unable to infer or quantify any actual change occurring, there cannot be any justification for treating it as a standardized, conventional, or canonical measure of change. In fact there is simply no way of stating what changes are occurring in the system using the standard variational Price partition -- it is as arbitrary as any of the other infinite number of possible paths, with each alternative path potentially attributing completely different quantities to variational and transformational changes. 

We can note that $\Delta x$ and $\Delta \varphi$ represent net displacements parallel to the abscissa and the ordinate, and as such their quantification can be considered meaningful, if of somewhat limited use. However, in contrast, the expressions $\varphi_0 (\Delta x)$ and $x'(\Delta \varphi)$ do \emph{not} represent a form of quantification or a measurement of any changes that have actually occurred, whatsoever. 

The classic Price partitioning (Eq. \eqref{eq:price_classic}) is certainly compatible with the total system change observed, but so are an infinite other possible (and equally valid) partitioned measurements. To understand then what it means to measure transformational and variational changes (and by extension the selection effect) we need a more general way to quantify system changes that accounts for possible path-dependency. 

\subsection*{Generalized Price equation}
To understand and properly account for the path-dependent nature of the Price equation we need a generalized approach to measuring variational and transformational changes in the system.  It is important to note that the total system property $\phi$ is a state variable, and that the total change that the system undergoes, $\Delta \phi$  (which indicates the difference between final and initial state of the system), is a \emph{path-independent} change, such that any path with the same endpoints will result in the same overall net change.  A contour map plotting values of $\phi$ across all values of $x$ and $\varphi$ will thus represent a scalar potential field (Fig. \ref{Fig:contourmap}b). As such, the gradient of the scalar field $\phi$ will be a conservative vector field, $\nabla \phi$, and if we were to determine the total change along any path $C$ in such a field (by integrating along that path) the total change we measure will simply be the difference between the final and initial states of the system -- that is, the net displacement. For any given group $i$ in the system this gives
\begin{align} \label{eq:conservative_field}
  \Delta \phi_i  \;&=\; \int_C \nabla \phi_i  \cdot \mathrm{d}\mathbf{r} \;=\; \phi'_i \;-\; \phi_{0_i} ,
\end{align}
where $\mathrm{d}\mathbf{r} = \langle \mathrm{d} x, \,\mathrm{d} {\varphi} \rangle $. As would be expected, any change along a closed path in a conservative vector field (a path ending at the point where it began) will result in a total system change of zero (${\oint \nabla \phi \,\mathrm{d}\mathbf{r} =0}$). 

As a state variable we can write the differential change in $\phi(x,\varphi)$ in exact or total differential form
\begin{align} \label{eq:total_diff_form}
  d \phi_i  &=\, \nabla \phi_i  \cdot \mathrm{d}\mathbf{r} \;=\; \frac{\partial \phi_i (x, \varphi)}{\partial x_i} \, dx_i \;+\; \frac{\partial \phi_i(x, \varphi)}{\partial \varphi_i}\, d\varphi_i.
\end{align}
This gives us a differential form which breaks down some small amount of total change, $\phi$, into the individual contributions designated as variational, $V_i$, and transformational, $T_i$, changes (represented on the RHS by the first and second terms, respectively). If we were to integrate expression \eqref{eq:total_diff_form} we would obtain, as expected, the net change in the state variable for $\phi_i$: $\Delta \phi$. Eq \eqref{eq:total_diff_form} can be represented as follows,
\begin{align} \label{eq:exact_inexact}
  d \phi_i  \;=\; \delta V_i \;+\; \delta T_i.
\end{align}

It is important to note here that despite $\phi$ being a state variable and hence the changes in its value being path-independent (and thus representable by an exact differential) its two components $V_i$ and $T_i$ are not path independent, and thus cannot be determined simply by the difference between the final and initial state of the system (as has been implicitly assumed with the classic Price equation). Total variational and transformational changes will depend on the \emph{specific} paths, $C_i$, taken by the various group/species $i$. Because of $V_i$'s and $T_i$'s path dependence we use $\delta V_i$ and $\delta T_i$ in Eq \eqref{eq:exact_inexact} to represent the small or differential changes in the variational and transformational effect made by the $ith$ group/species, where $\delta V_i = \frac{\partial \phi_i }{\partial x} \, dx$ and $\delta T_i = \frac{\partial \phi_i }{\partial\varphi} \, dx$. (The fact that we are dealing with \emph{inexact} differentials is indicated by the use of $\delta$ instead of $d$ to denote a small or differential change in the variable.) 

Because of path dependence of $V$ and $T$, integrating $\delta V_i$, for example, along two different paths $C_1$ and $C_2$ will give two different measures of the variational change in the system, $\int_{C_1} \delta V_i \neq \int_{C_2} \delta V_i$. However, despite both variable's path dependence, the effects of variational and transformational changes compensate each other and the total property change $\Delta \phi$ remains path independent. (Note the similarity with the formulation of the First Law of Thermodynamics, where the change in the internal energy of a system, $U$, can be represented by changes in heat, $q$, and work, $w$, in total differential form, $dU= \delta q + \delta w$.) This means that we cannot explicitly write out general expressions for $V$ and $T$ in terms of the system' state, nor quantify their changes without knowing more specific details about the trajectory of the system change or the functional relationship between the state variables, $x$ and $\varphi$. 

To then quantify the total variational and transformational change for some system property (e.g., trait or ecosystem value), $\Delta \phi$ we simply sum across all $i$ groups,   
\begin{align} \label{eq:Price_true}
  \Delta \phi_{\mathrm{total}}  &= \color{red}\underbrace{\color{black} \mathlarger{\sum}_i \int_{C_i} \frac{\partial \phi_i (x_i, \varphi_i)}{\partial x_i} \, dx }_{\substack{ \text{Variational change,}  \\ \text{V} } } \color{black}\quad\quad\quad\quad\quad\quad  \notag \\
  &\quad \quad\quad\quad\quad\quad  +\; \color{blue}\underbrace{\color{black} \mathlarger{\sum}_i \int_{C_i} \frac{\partial \phi_i(x_i, \varphi_i)}{\partial \varphi_i}\, d\varphi_i }_{\substack{ \text{Transformational change,} \\ \text{T} } } . 
\end{align}
This allows us to find expressions for variational and transformational changes by integrating along the paths of all individual groups or subpopulations. For a set of smooth curves, $C_i$  (and by recalling that the system state at any point in space is $\phi(x,\varphi)= x \cdot \varphi$), we can establish a set of parametric equations for a parameter $t$ that defines the trajectory, $x_{0_i} \leq x_i(t) \leq x'_i$ and $\varphi_{0_i} \leq \varphi_i(t) \leq \varphi'_i$, 
\begin{align} \label{eq:price_parameterized}
  \Delta \phi  &= \sum_i \int_{C_i}  \, \varphi_i(t) \; \frac{d x_i(t)}{dt}\, dt \quad\quad\quad\quad\quad\quad\quad\quad\quad  \notag \\
  & \quad\quad\quad\quad\quad +\;\; \sum_i \int_{C_i} x_i(t)\;\frac{d \varphi_i(t)}{dt}\, dt .
\end{align}
If we only know the initial and final states of the state variables, then choosing any path will be arbitrary. There are an infinite number of possible paths corresponding to any given initial and final state. Furthermore the paths for each entity $i$ need not be identical, nor follow along the sides of the rectangle connecting the two endpoints. Because the paths and their partitioned components are non-identifiable and thus non-quantifiable from the information available, simply knowing the net displacements that have occurred in the system will not allow us to quantify $V$ and $T$.  

If, however, we know the full path and integrate along the trajectory followed using Eq. \eqref{eq:price_parameterized} we can potentially determine the variational and transformational changes.  Take, for example, a given entity or individual $k$ with a path $C_k$ defined by $x_k(t)=x_0 + t$ and $\varphi_k(t)= \varphi_0 + t^2$ for $t\in [t_0,t_f]$. Partitioning $k$'s contribution to the total variational and transformational change using Eq. \eqref{eq:price_parameterized} (and setting $t_0=0$, $x_k(t_f)=x'_k$ and $\varphi_k(t_f)=\varphi'_k$) gives us a variational change $V_k = \frac{1}{3} \Delta (x_k\cdot \varphi_k) - \frac{1}{3} x_0 \Delta \phi_k + \frac{2}{3} \phi_0 \Delta x_k$, and a transformational change $ T_k=\frac{2}{3} \Delta (x_k\cdot \varphi_k) + \frac{1}{3} x_0 \Delta \varphi_k - \frac{2}{3} \varphi_0 \Delta x_k$. 

In the case of this (and other similar continuous paths) the solutions for both $V$ and $T$ can be expressed as a combination of the two discrete paths along opposite edges of the rectangle: $V_k = (\frac{2}{3} \varphi_{0} +\frac{1}{3} \varphi'_k ) \, \Delta x_k$, and $T_k = (\frac{2}{3} x'_k +\frac{1}{3} x_{0}) \, \Delta \varphi_k$, here indicating that 2/3 of the changes in $V$ and $T$ are given by the classic partitioning, while 1/3 of the changes are given by the alternate (upper left) path. Both are clearly different from the $V$ and $T$ expected from the classic Price partitioning in Eq. \eqref{eq:price_foundation}. Also note how the sum of both changes still return the net displacement $\Delta (x_k\cdot \varphi_k)$, as expected. 

The classic Price partitioning (lower right edge path), and the alternative path (upper left edge path) obtained from simple algebraic manipulation (Eqs. \eqref{eq:classic_partition}-\eqref{eq:alt_partition}) can be easily recovered using the general expression given by Eq. \eqref{eq:price_parameterized} (See Box 1 for an example where all entities have the same initial state).
\end{multicols}
\begin{tcolorbox}[breakable, enhanced]
    \centerline{\textbf{Box 1}} 
    \centerline{\textbf{Quantifiying variational and transformational effects along discrete paths}}
    The system change described in Fig \ref{Fig:contourmap}c shows the displacements for three species between initial $(x_i, \varphi_0)$ and final states $(x'_i,\varphi'_{0_i} )$, for $i\in \{1,2, 3\}$. The equations along the two discrete paths given by simple algebraic manipulation in Eq. \eqref{eq:classic_partition} and \eqref{eq:alt_partition} can be recovered from the general partitioning equation given in Eq. \eqref{eq:Price_true} by integrating piecewise along either the true Path $A^*  B^*$ (Eq. \eqref{eq:alt_partition}, upper left edge) or Path $AB$ (Eq. \eqref{eq:classic_partition}, lower right edge). For the traditional Price equation, Path $AB$, the parameterized equations are $x_{0_i} \leq x_i(t) \leq x'_i$ and $\varphi_i(t)= \varphi_{0}$ for $t\in[t_0,t_1]$ along $A$, and $x_i(t)= x'_{i}$ and $\varphi_{0}\leq \varphi_i(t) \leq \varphi'_i$ along $B$ for parameter $t\in[t_1,t_f]$. Integrating piecewise along the total path of $AB$ we get
      \begin{align} 
      \Delta \phi_{\mathrm{total}}  \,&=\, \sum_i \Bigl[\quad \int_{A_i}\delta V_i    \quad+  \int_{A_i}  \delta T_i  + \int_{B_i} \delta V_i + \int_{B_i} \delta T_i \; \Bigr] \notag \\
      \,&=\, \sum_i  \Bigl[ \varphi_{0} \int_{x_{0_i}}^{x'_i} dx_i \;   +  \quad\; 0 \quad +  \quad\; 0 \;\; \quad+ \, x'_i\int_{\varphi_0}^{\varphi'_{i}}d\varphi \; \Bigr] \notag \\
      \,&=\, \;  \quad\quad\; \sum_i  \varphi_{0} (\Delta x_i) \quad +  \quad\; \sum_i x'_i (\Delta \varphi_i) \label{eq:classic_eg}
    \end{align}

    In our case case study here (Fig. \ref{Fig:contourmap}c), Path $A^*  B^*$ is depicted as the true path.  The parameterized equations are given by $x_i(t)= x_{0_i}$ and $\varphi_{0}\leq \varphi_i(t) \leq \varphi'_i$ along $A^*$, and $x_{0_i} \leq x_i(t) \leq x'_i$  and  $\varphi_i(t)= \varphi'_{i}$ along  $B^*$. Integrating piecewise along the total path we get
      \begin{align} 
      \Delta \phi_{\mathrm{total}}  \,&=\, \sum_i \Bigl[\;\int_{A^*_i}\delta V_i    \;\;+\;  \int_{A^*_i}  \delta T_i  \;\quad\;+ \;\;\int_{B^*_i} \delta V_i \quad \; + \quad \;\int_{B^*_i} \delta T_i \; \Bigr] \notag \\
      \,&=\, \sum_i  \Bigl[ \quad 0 \;\;   \quad\;+ \; x_{0_i} \int_{\varphi_{0}}^{\varphi'_i} d\varphi_i  \;\; +  \; \varphi'_i\int_{x_{0_i}}^{x'_{i}}dx_i \;\;+ \,\quad 0 \; \Bigr] \notag \\
      \,&=\, \;  \quad\quad\quad\; \sum_i x_{0_i} (\Delta \varphi_i) \quad +  \quad\; \sum_i  \varphi'_{i} (\Delta x_i) \label{eq:alt_eg}
    \end{align}
    We see two different quantities for the variational and for the transformational effect (Eq. \eqref{eq:classic_eg} and Eq. \eqref{eq:alt_eg}) depending on which of the two discrete paths taken. In our specific example here the \emph{Price selection} term, which is the covariance component of the variational change term, will be measured differently depending on the trajectory. From inspection (Fig. \ref{Fig:contourmap}c) the selection effect measured in the classical way (along the lower right edge) will be zero (all species start with the same per capita property $\varphi_0$), while the selection effect along the upper left corner (which we assumed here to be the true path) will be positive.
\end{tcolorbox}
\begin{multicols}{2}
In the classic selectional Price equation the selection effect, $S$, purportedly measures the role of selection in the system and it is quantified by the covariance between a growth rate of an entity and its corresponding property/trait value, $S =\mathrm{cov}\left[ W ,\, \Phi_0 \right]$. Specifically, as traditionally formulated, it  measures a portion of the total variational change $V$  when the total change is assumed to move along the bottom right edge of the rectangle connecting the initial and final states ($V\rightarrow T$, Fig. \ref{Fig:contourmap}a). However, just as variational change cannot be quantified without knowing the true full path of change in the system, neither can the selection effect. The Price selection term as traditionally calculated is thus an arbitrary quantity with no inferential meaning, nor value as a standardized quantity. To determine the true Price selection effect $S$ would require partitioning the variational term in Eq. \eqref{eq:Price_true} to find a general path-dependent expression for selection (See Box 2).  
\end{multicols}
\begin{tcolorbox}[breakable, enhanced]
    \centerline{\textbf{Box 2}} 
    \centerline{\textbf{Generalized selection effect }}
    To generalize the measurement of selection as the covariance of the property/trait value and some measure of change or growth we need to further partition the variational term given in Eq. \eqref{eq:price_parameterized}.  For a set of $n$ continuous paths $C_i$, corresponding to the trajectory of change for $n$ groups/species, the parameterized equations for this system will be given by $x_i(t)$ and $\varphi_i(t)$, where $t\in [t_0,t_f$] and with initial states $x_{0_i} = x_i(t_0)$, $\varphi_{0_i} = \varphi_i(t_0)$, and final states $x'_{i} = x_i\,(t_f)$, $\varphi'_{i} = \varphi_i(t_f)$. Integrating along the $n$ paths for each species and taking the average of all contributions to the variational change across the $n$ entities/species gives
    \begin{align}
      \frac{1}{n}\sum_i \int_{C_i} \delta V_i  \,=\, & \color{red}\underbrace{\color{black} \vphantom{\Bigg()} \frac{1}{n} \sum^n_i \int^{t_f}_{t_0} \varphi_i(t) \left( \frac{dx_i(t)}{dt} \,-\, \frac{1}{n} \sum^n_k \frac{dx_k(t)}{dt}\right) dt}_{\substack{ \text{Selection effect} } } \color{black} \;\qquad\qquad \notag \\
      &\qquad\qquad\qquad\qquad\qquad\qquad +\;\frac{1}{n}\sum^n_i \int^{t_f}_{t_0}  \varphi_i(t) \, \frac{1}{n}\,\sum^n_k  \frac{dx_k(t)}{dt} dt .
    \end{align}
    The first term on the RHS in the expression above can be seen as a generalized version of the Price selection effect. If we assume the trajectory for each species/group is the one assumed in the classic price equation, then integration gives a selection effect equal to $\mathrm{Cov}[\Delta X, \Phi_0]$, where $\Delta X$ and $\Phi_0$  represent random variables for  the change in abundances and the initial per capita property value, respectively. 
    
    If we wish to express the selection effect in terms of fitness relative to the initial density, i.e., $w= x'/x_0$, then we can replace $\frac{dx(t)}{dt}$ with $x_0\frac{dw(t)}{dt}$ in the selection term above, and then average across the total initial number of individuals (i.e., divide by $\sum_j x_{0_j}$) to get
   \begin{align}
      \substack{ \text{Selection}\\ \text{effect} }  \,=\, S \,&=\, \sum^n_i \int^{t_f}_{t_0} f_i\,\varphi_i(t) \left(\; \frac{dw_i(t)}{dt} \,-\,  \sum^n_k f_k\,\frac{dw_k(t)}{dt}\right) dt ,
    \end{align}
    where $f_i=x_{0_i}/\sum_j x_{0_j}$ (Appendix \ref{appendix_gen_selection}). The above expression gives us the \emph{general} form of the Price selection effect, $S$. When each species/group changes over time along the $V\rightarrow T$ path assumed in the classic Price equation (lower right path Fig. \ref{Fig:contourmap}a), then integrating the above expression yields the expression for selection derived in Eq. \eqref{eq:price_classic}: $\mathrm{Cov}\left[ W ,\, \Phi_0 \right]$, where $W$ and $\Phi_0$ are random variables for fitness and the initial per capita property value, respectively.
\end{tcolorbox}
\begin{multicols}{2}

\subsection*{Discussion and Conclusions}
For an inexact differential there will be no function that corresponds to the variable of interest and thus no way of defining the variable based on its position in state space. What this means for the Price equation is that there exists no possibility of partitioning the total changes and then quantifying the variables needed to measure effects arising from variational, $V$, and transformational, $T$, changes by knowing the various states of the system at various times, or by measuring displacements between points in state space. The paths and their partitioned components are non-identifiable and thus non-quantifiable.  No additional information can be obtained from just knowing the initial and final states (net displacements) of individual species or groups. 

One can illustrate the underlying issues and mathematical principles involved by considering a simple intuitive case of a change in elevation when following a path up a mountain. If elevation changes with longitude, $x$, and latitude, $y$, and if elevation can be stated as a function $z = f(x, y)$, then any elevational change $z$ will simply be the difference between initial and final points in the path taken, $\Delta z$. Likewise, one can measure the net distance gained along the longitudinal, $\Delta x$, and latitudinal, $\Delta y$, gradients as the displacement along each axis. However, one \emph{cannot} measure the \emph{elevation gains} made in the East-West (longitudinal) direction, $x$, or the change in elevation in the North-South (latitudinal) direction, $y$, as a function of the initial and final states the system.  For example, in the case where elevation is defined by $z(x, y)=x\cdot y$, one will not be able to use the expression $y_0 \Delta x$, nor $y' \Delta x$, to quantify gains made along the East-West latitudinal $y$-axis; these expressions define two very different paths up the mountain and neither is more privileged or meaningful than the other (or than any other of the infinite number of possible paths; Fig. \ref{Fig:contourmap}b). Elevation gains along the latitudinal and longitudinal axis are path-dependent, and any attempt to measure the actual change in elevation made along either axis will require integration along the actual path traveled. In the exact same way one cannot use the Price equation to quantify the gains in property value that were made by growth in abundance with $\varphi_{0_i} \Delta x$ or $\varphi'_{i} \Delta x$, despite the net increase in abundance itself $\Delta x_i$ being quantifiable.   

One possible way of addressing the issues outlined here is to use null experiments to try to breakdown the total system change into smaller parts, but even then, unless one has knowledge of the specific path the system followed over time, it is unlikely any real or even meaningful quantities can be measured \citep[see Pillai and Gouhier in][]{bourrat.godsoe.ea_23}.  For example, in biodiversity ecology the Loreau and Hector partitioning \citep{loreau.hector_01a,pillai.gouhier_19} can be considered an extension of the Price equation that attempted (unknowingly) to control for a part of this problem by using explicit null experiments to separate out from the total change observed those effects arising from variational growth among individual species \citep[see][]{pillai.gouhier_19}. In such studies null experiments are conducted to \emph{directly} measure a possible value of $\phi_{_V}$ from Eq. \eqref{eq:price_aggregate}, $\phi' = \phi_{_V} + \Delta \phi_{_T}$, which in this case is simply defined as the monoculture growth rates expected of species when grown independently of each other. Transformational effects, $\Delta \phi_{_T}$, then simply become the difference between the null expectation and the final observed property when species are subsequently grown together in mixtures. This use of an experimental null hypothesis -- where species were grown apart in order to allow researchers to properly distinguish between transformational and variational effects, largely in the hopes of further partitioning the transformational effect-- was in some ways a progressive (if somewhat flawed) step forward. The problem of course was that, although the Loreau-Hector experimental partitioning allowed one to define a type of transformational effect relative to a given null expectation, it could not \emph{further} partition this effect and measure its smaller compartments -- and ultimately for the same reasons outlined in this paper.  One can conduct experiments to `anchor' intervening points in the state space between the initial and final state in order to measure smaller displacements (like with the above null experiments), but there will still be no way to make any inferences or claims beyond simply scoring the newly observed intermediate states. The problem of making inferential claims based on the variational growth rates of individual entities remains.  

There is simply no way to circumvent the logical, mathematical and measurement issues outlined here. The non measurability of variational and transformational change is a fundamental feature of any attempt at quantifying variables represented by path or non-state functions.  In the Price equation both of the key changes  are non-identifiable and thus non-measurable. Furthermore, this problem of non-identifiability cannot be bypassed by arbitrarily deciding on a path that can be used as the standard, canonical, or conventional measure of change. Although any chosen path (and its measurements) will be compatible with the total change observed, so will an infinite number of other paths and quantities. The logical and mathematical demonstration made here about non-measurability and non-identifiability in the Price equation can be further extended to other areas of biology where computational tractability is often mistaken for inference or a meaningful description of change, and serves as a reminder that computational convenience cannot substitute for conceptual analysis.

\end{multicols}
\bibliographystyle{ecology_letters}
\bibliography{pillai_2025_biblio.bib}

\setcounter{section}{0} \renewcommand{\thesection}{A\arabic{section}}
\setcounter{equation}{0} \renewcommand{\theequation}{\thesection.\arabic{equation}}

\section*{Appendix}
\allowdisplaybreaks

\section{Generalized selection} \label{appendix_gen_selection}
The derivation of the generalized Price equation selection term (expressed as the covariance of fitness and the property/trait value) is shown below. We first state the variational change $V$ in terms of the rate of change of growth or fitness relative to the initial group $i$ abundance,
\begin{align} \label{eq:app_variational}
      V &\,=\, V_1 \,+\, V_2 \,+\, V_3\,+ \ldots  +\, V_n \notag \\
      &\,=\,  \sum^n_i \int^{t_f}_{t_0} \varphi_i(t) \; \frac{dx_i(t)}{dt} dt \notag \\ 
      &\,=\,  \sum^n_i  \int^{t_f}_{t_0} \varphi_i(t) \; x_{0_i} \, \frac{dw_i(t)}{dt} dt .
\end{align}
After recalling that the covariance of two random variables $X$ and $Y$ can be expressed as $\mathbb{E}[Y(X-\overline{X})]$, we can then rewrite Eq. \eqref{eq:app_variational} in order to isolate the term expressing the covariance between $\varphi$ and the instantaneous fitness $\frac{dw_i(t)}{dt}$. We first need to state the variational change as the average for the total number of individuals,  $N=\sum_n x_{0_i}$, across all $n$ groups (with the initial relative frequency of group $i$ being $f_i = \frac{x_{0_i}}{N}$),
\begin{align} \label{eq:app_variational_ave}
      \frac{1}{N}V &\,=\,  \frac{1}{N}\,\sum^n_i x_{0_i} \; \int^{t_f}_{t_0} \varphi_i(t) \;  \frac{dw_i(t)}{dt} dt \notag \\ 
      &\,=\,  \frac{1}{N}\, \sum^n_i x_{0_i} \, \int^{t_f}_{t_0} \varphi_i(t) \left( \frac{dw_i(t)}{dt} \,-\, \frac{1}{N} \sum^n_{k=1} x_{0_k}\, \frac{dw_k(t)}{dt}\right) dt \notag \\
      &\qquad\qquad\qquad\qquad\qquad\qquad +\;\frac{1}{N} \sum^n_i x_{0_i} \;\int^{t_f}_{t_0}  \varphi_i(t) \, \frac{1}{N}\,\sum^n_{k=1} x_{0_k}\, \frac{dw_k(t)}{dt} dt \notag \\
      &\,=\,   \, \sum^n_i f_i  \, \int^{t_f}_{t_0} \varphi_i(t) \left( \frac{dw_i(t)}{dt} \,-\,  \sum^n_{k=1} f_k \, \frac{dw_k(t)}{dt}\right) dt \notag \\
      &\qquad\qquad\qquad\qquad\qquad\qquad +\; \sum^n_i f_i \;\int^{t_f}_{t_0}  \varphi_i(t) \, \sum^n_{k=1} f_k \, \frac{dw_k(t)}{dt} dt .
\end{align}
The first term in Eq. \eqref{eq:app_variational_ave} above gives the generalized Price selection term,
\begin{align}
      \substack{ \text{Selection}\\ \text{effect} }  \,&=\, \sum^n_i \int^{t_f}_{t_0} f_i\,\varphi_i(t) \left(\; \frac{dw_i(t)}{dt} \,-\,  \sum^n_k f_k\,\frac{dw_k(t)}{dt}\right) dt .
\end{align}
The reader can confirm for themselves that when the system's trajectory follows along the path expected for the classic Price equation the selection term will yield the expected expression $\mathrm{Cov}\left[ W ,\, \Phi_0 \right]$.

\end{document}